\documentclass[sigconf,nonacm]{acmart}
\title{What Top-10 Checks Miss: Calibrating Retriever Upgrades Across Context Budgets}
  \author{Muhammad Aimal Rehman}
  \affiliation{%
    \department{Department of Mathematics \& Statistics}
    \institution{Georgia State University}
    \city{Atlanta}
    \state{GA}
    \country{USA}}
  \email{mrehman3@gsu.edu}

  \author{Chi-Kuang Yeh}
  \affiliation{%
    \department{Department of Mathematics \& Statistics}
    \institution{Georgia State University}
    \city{Atlanta}
    \state{GA}
    \country{USA}}
  \email{cyeh@gsu.edu}
  
\begin{document}
\begin{abstract}
A retriever upgrade can improve average retrieval effectiveness while moving relevant evidence beyond the context available to a downstream application. This creates a problem for services that supply the same ranking to applications with different context budgets. We use conformal risk control to calibrate a query-level choice between the incumbent and candidate rankings. The policy treats the loss of a previously successful retrieval at any evaluated depth as a regression. On Natural Questions, evaluation at the largest cutoff missed most regressions at smaller budgets. Joint calibration reduced these losses and preserved more retrieval utility than random switching at similar observed risk, although empirical risk narrowly exceeded the target. In an exploratory question-answering study, the policy preserved more previously correct answers than unrestricted replacement while retaining much of its accuracy gain.
\end{abstract}
\ccsdesc[500]{Information systems~Evaluation of retrieval results}
\ccsdesc[300]{Information systems~Retrieval models and ranking}
\keywords{retriever upgrades, negative flips, conformal risk control, retrieval evaluation}
\maketitle

\section{Introduction}

An improvement in aggregate retrieval effectiveness can conceal regressions on individual queries. Consider a retriever upgrade that moves the first relevant document from rank two to rank eight. A search interface displaying ten results still presents the relevant document, whereas a question-answering system consuming only the first three results loses all judged relevant evidence. An evaluation at depth ten would overlook this regression entirely.

This problem arises when a retrieval service supplies a common ranking to downstream applications with different context budgets. If the budget is unknown when the ranking is selected, the service must decide whether to replace the incumbent retriever while accounting for the consequences of that decision across multiple retrieval depths.

Previous research has examined negative flips following model updates~\cite{yan}, risk-sensitive ranking relative to an incumbent system~\cite{wang}, and selective query processing~\cite{mothe}. More recently, RAGFlip~\cite{flip} has characterized query-level regressions in retriever upgrades and evaluated fixed-budget retrieval combinations. Related studies have investigated uncertainty-based retrieval refinement~\cite{albishre} and the effectiveness of query-dependent routing~\cite{mars}. An open question is how to calibrate a single replacement decision when preserving retrieval success across several context budgets is itself the objective.

Previous studies on multi-hop~\cite{rehman_multihop} and agentic~\cite{rehman_agentic} retrieval-augmented generation (RAG) have examined conformal filtering of generated claims to improve factual reliability. Here, we investigate an earlier stage of the pipeline, where the decision concerns which evidence reaches the language model. We formulate retriever replacement as a conformal risk control problem~\cite{crc}, defining a regression as the loss of any previously successful retrieval across a specified set of depths.

Our central contribution is a query-level calibration framework that uses the earliest evaluated depth at which the incumbent succeeds to characterize this joint regression event. We examine how frequently conventional depth-specific evaluation overlooks regressions, whether learned switching preserves greater retrieval utility than randomized selection under comparable risk, and how selective replacement compares with ranking fusion. Finally, we investigate whether preserving retrieval successes translates into greater preservation of previously correct answers across language models.

\section{Methodology}
\subsection{Retrieval Risk and Utility}
For query $q$, let $H_r(k)$ indicate whether ranking $r$ contains a judged relevant document in its first $k$ results. Write $b$ for BM25, $c$ for the candidate, and $K=\{1,3,5,10\}$. A candidate incurs a regression if it loses a BM25 hit at any evaluated depth:
\[
D(q)=\max_{k\in K} H_b(k)\bigl(1-H_c(k)\bigr).
\]
Only queries with $E=H_b(10)=1$ can incur a regression. For each such query, let $k_b=\min\{k\in K:H_b(k)=1\}$. Then $D(q)=1-H_c(k_b)$. BM25 has no earlier evaluated success to lose, and a candidate hit at $k_b$ persists at all larger depths. Thus, moving the first hit from rank two to three preserves every evaluated success, whereas moving it from three to four incurs a loss.

The policy returns ranking $r_t=c$ if the score $s(q)>t$ and $r_t=b$ otherwise. We measure risk and utility as
\begin{align}
R(t)&=\Pr\{s(q)>t,\ D(q)=1\mid E=1\},\\
U(t)&=\mathbb{E}\left[|K|^{-1}\sum_{k\in K}H_{r_t}(k)\right].
\end{align}
Risk counts each eligible query at most once. Utility averages over all queries, including those on which BM25 fails. We retain the same denominator for the loss at ten and the loss at any depth. The former event is a subset of the latter, so the difference measures regressions visible only at shorter depths. A bound on $R(t)$ gives no separate guarantee for queries switched to the candidate or for each subgroup defined by $k_b$.

\subsection{Learning and Calibration}
\paragraph{Switching score.}
For each candidate, we fit logistic regression ($L_2$ penalty, $C=1$) on standardized features. During training we compare the binary profiles $(H_b(k))_{k\in K}$ and $(H_c(k))_{k\in K}$ and exclude ties. Among the remaining queries, the positive class comprises those on which the candidate preserves every BM25 hit, equivalently reaching its first successful cutoff earlier. Tied profiles remain in calibration and testing.

The 22 features require no judgments at inference. For each ranking we use the scores at ranks one and ten, the gaps from the top score to ranks two and ten, and the population standard deviation of the top ten scores. We divide each gap from the top score to ranks two, four, and six by the gap to rank ten plus $10^{-10}$. We also count shared documents at each depth in $K$ and record the reciprocal rank of each ranking's first document in the other top ten (zero if absent).

\paragraph{Risk calibration.}
Conformal methods have addressed retrieval score refinement~\cite{intrator}, sequential ranking decisions~\cite{xu}, and departures from a reference policy~\cite{prinster}. We apply the rank argument of conformal risk control~\cite{crc} to paired retrieval losses. For $m$ eligible calibration queries, set $Z_i=s(q_i)$ if $D(q_i)=1$ and $Z_i=-\infty$ otherwise. For target $\alpha\in(0,1)$, let $j=\lfloor(m+1)\alpha\rfloor$. Set $t$ to the $j$th largest $Z_i$ if $j>0$ and to $+\infty$ otherwise.

Conditional on the independent fit and $m$, assume the eligible calibration examples and a new eligible query are exchangeable. The policy incurs a regression exactly when $Z_{\rm new}>t$. By symmetry,
\[
\Pr\{Z_{\rm new}>t\mid E_{\rm new}=1\}
\leq j/(m+1)\leq\alpha.
\]
A strict exceedance places the new score among the largest $j$ pooled scores. Ties at the threshold retain BM25 and can only lower the exceedance probability. The bound averages over calibration samples and new eligible queries. A realized test fraction can exceed $\alpha$. No relevance judgments or estimates of the downstream budget are needed to apply the fitted threshold.

\section{Evaluation}
\paragraph{Data and protocol.}
We hold the retrieval runs fixed so that differences between policies reflect how they use the rankings. We use public KILT rankings~\cite{runs} for BM25, Promptriever~\cite{prompt}, and RepLLaMA~\cite{rep}. On KILT Natural Questions (NQ) development data~\cite{kilt,nq}, we pool Wikipedia page identifiers across annotated answers. We permute the 2,837 sorted question identifiers with NumPy's default generator (seed 251227), assigning 1,134 questions to training, 851 to calibration, and 852 to testing. All policies share these partitions. We weight both candidates equally.

Pilots on KILT HotpotQA (5,600 questions) and MS MARCO (6,980 development queries) informed the depth comparison and random controls~\cite{hot,ms,msruns}. We report descriptive checks for the same two candidates on HotpotQA and for Gemma, Jina v5, SBERT, and SPLADE on MS MARCO. Before the full NQ run, we fixed the primary comparisons on the first split at $\alpha=5\%$. Other targets and 30 overlapping splits assess sensitivity. These splits share queries and cannot serve as independent replications.

\paragraph{Comparison policies.}
Retaining BM25 and always replacing it establish the endpoints. Depth-ten calibration replaces $D$ with $H_b(10)(1-H_c(10))$. This isolates the effect of the loss definition while keeping the fitted score fixed. The Bonferroni policy takes the largest of four thresholds calibrated at $\alpha/4$ on the same eligible population. Calibrated uniform switching substitutes independent uniform scores and averages over 200 repetitions of calibration and evaluation. A separate control computes expected performance under random switching at the learned policy's observed switch rate. Reciprocal rank fusion (RRF)~\cite{rrf} sums reciprocal ranks with offset 60 over each ranking's top 100 documents, breaking ties by numeric identifier. Joint RRF uses its own fitted score to choose between BM25 and fusion.

\paragraph{Statistical analysis.}
Our first contrast measures the reduction in risk from replacing depth-ten calibration with joint calibration, evaluating both policies across $K$. The second measures the utility gain of joint logistic switching over calibrated uniform switching. Positive differences favor the learned joint policy in both comparisons. We bootstrap 10,000 whole-query samples, preserving candidates, policies, and depths together and recomputing eligibility counts. Inference conditions on the fits, calibration sets, and random replicates. Each estimate must reach one percentage point (pp) with a positive lower endpoint of its central 97.5\% percentile interval (approximately 95\% family coverage). Our combined criterion also requires depth-ten calibration to exceed the joint risk budget, observed joint risk at most 5\%, and positive utility gains under both frequency and observed-risk matching. Other intervals are descriptive 95\% intervals. We compute differences before rounding the displayed rates.

\begin{table}[t]
\caption{NQ test results (\%). Both loss columns use 543 eligible queries per candidate. Switch rate and utility use all 852 queries. Selecting fusion counts as a switch.}
\label{tab:main}
\centering
\begin{tabular}{lrrrr}\toprule
Policy & Switch & Utility & Any loss & At ten\\\midrule
BM25 &0.00&46.95&0.00&0.00\\
Unrestricted &100.00&74.90&14.36&2.95\\
Depth ten &100.00&74.90&14.36&2.95\\
Bonferroni &48.18&65.16&2.39&0.74\\
Calibrated uniform &35.46&56.80&5.09&1.09\\
Joint logistic &72.42&70.77&5.06&1.66\\
Joint RRF &100.00&67.87&3.87&0.92\\
\bottomrule\end{tabular}
\end{table}

\section{Results}
\paragraph{Regressions across depths.}
Depth-ten calibration accepted every replacement (Table~\ref{tab:main}). Across the same 543 eligible queries for each candidate, 32 of 1,086 pairs lost a hit at ten, yet 156 lost a hit somewhere in $K$. Thus, 124 of 156 regressions (79.5\%) escaped detection at ten. The loss rate at ten alone was 2.95\%, well within the nominal budget, while risk across all depths reached 14.36\%.

Joint calibration reduced the count to 55 (30 for Promptriever and 25 for RepLLaMA), a reduction of 9.30 pp (97.5\% CI [6.94, 11.84]). Both primary contrasts met their thresholds, but the combined criterion failed. Observed risk was $55/1086=5.0645\%$ (95\% CI [3.44\%, 6.77\%]), just above the 5\% ceiling.

\begin{table}[t]
\caption{Losses by earliest BM25 success. Lost counts unrestricted regressions. Hidden counts those with a hit at ten. Joint losses remain after calibration.}
\label{tab:prefix}
\centering
\begin{tabular}{rrrrr}\toprule
$k_b$ & Pairs & Lost & Hidden & Joint losses\\\midrule
1 &440&88&86&18\\
3 &314&32&28&22\\
5 &166&20&10&9\\
10 &166&16&0&6\\\midrule
Total&1,086&156&124&55\\\bottomrule
\end{tabular}
\end{table}

A post hoc breakdown by $k_b$ (Table~\ref{tab:prefix}) shows where the policy helped most. Among 88 pairs that lost a rank-one hit under unrestricted replacement, 86 still had a hit at ten. Of 101 prevented regressions, 70 occurred on pairs for which BM25 succeeded at rank one. Among pairs with $k_b=3$, however, 22 of 314 still lost a hit (7.01\%), illustrating the variation that a population-level target permits.

\paragraph{Value of query selection.}
The learned policy switched about twice as often as calibrated uniform switching and gained 13.98 pp in utility (97.5\% CI [12.14, 15.84]). The observed risk difference of $-0.026$ pp fell within the prespecified 0.5 pp tolerance, without establishing equivalence. Holding the expected number of replacements fixed reduced the utility advantage to 3.58 pp [2.59, 4.59]. This remaining gain reflects which queries the learned policy selected. Randomly reducing unrestricted switching to match observed joint risk gave the learned policy a 13.93 pp advantage. Matching on test outcomes serves only as a retrospective comparison.

\paragraph{Sensitivity.}
At targets of 1, 2.5, 5, and 10\%, observed risks were 1.10, 2.49, 5.06, and 9.58\%, respectively, with utilities of 58.49, 66.29, 70.77, and 73.93\%. Across 30 splits at the 5\% target, Promptriever and RepLLaMA averaged 5.08\% and 5.12\% risk, exceeding the target on 15 and 16 splits. Retaining only the first NQ question per distinct set of gold pages and refitting yielded 4.78\% and 4.83\%, changing both the population and partitions. Mean risks across the six development comparisons ranged from 4.76\% to 5.00\%.

\paragraph{Ranking fusion.}
Joint RRF always selected fusion on NQ. Learned switching gained 2.90 pp in utility at 1.20 pp higher risk. Mixing each policy with BM25 to match the lower observed risk per candidate yielded a utility difference (switching minus fusion) of $-2.73$ pp [$-8.98$, 5.04], leaving the comparison inconclusive. On the first HotpotQA split, requiring both supporting pages at depths 3, 5, and 10 gave fusion 36.28\% utility at 6.09\% risk and switching 32.88\% at 4.93\%.

\begin{table}[t]
\caption{NQ reader results (\%). EM and token F1 average over questions, depths, and candidates. Loss uses eligible pairs. Random matches the expected switch frequency.}
\label{tab:reader}
\centering
\begin{tabular}{lrrr}\toprule
Reader and policy & EM & F1 & Loss\\\midrule
\multicolumn{4}{l}{GPT-5.4 mini (99 eligible)}\\
BM25&23.22&30.14&---\\
Unrestricted&36.00&46.16&25.76\\
Matched random&32.91&42.29&19.51\\
RRF&33.22&41.35&19.19\\
Joint logistic&33.94&44.04&17.17\\\midrule
\multicolumn{4}{l}{GPT-6 Luna (75 eligible)}\\
BM25&18.00&25.32&---\\
Unrestricted&28.28&38.99&27.33\\
Matched random&25.79&35.68&20.74\\
RRF&24.17&33.67&18.67\\
Joint logistic&26.83&37.20&14.67\\\midrule
\multicolumn{4}{l}{Claude Sonnet 4.6 (108 eligible)}\\
BM25&26.44&34.92&---\\
Unrestricted&38.17&49.48&22.69\\
Matched random&35.33&45.96&17.21\\
RRF&35.72&44.71&13.89\\
Joint logistic&36.06&47.65&15.28\\
\bottomrule\end{tabular}
\end{table}

\section{Downstream Question Answering}
Preserving a page hit need not preserve an answer. The reader may overlook a relevant passage, and additional context may lead it to abandon a correct answer. After examining retrieval outcomes, we evaluated GPT-5.4 mini, GPT-6 Luna, and Claude Sonnet 4.6 in sequence on the same questions with retrieval decisions fixed. This exploratory study offers no answer-level guarantee~\cite{crag}.

\paragraph{Reader protocol.}
After excluding one NQ test question without a usable normalized reference, we sampled 300 without replacement (seed 251258). For each page, we selected the earliest paragraph maximizing distinct query-term overlap after stopword removal. We truncated the title, selected paragraph, and up to three following paragraphs together to 144 tokens. Readers received one, three, or five excerpts in rank order and a common instruction to return a short supported answer or \texttt{UNKNOWN}.

We used OpenAI's \texttt{gpt-5.4-mini-2026-03-17} and \texttt{gpt-6-luna} and Anthropic's \texttt{claude-sonnet-4-6} without extended reasoning, limiting output to 96 tokens per provider's tokenizer. Reusing identical inputs gave 3,408 requests for 7,200 evaluation rows per reader. We normalized case, ASCII punctuation, English articles, and whitespace, took the best reference match per metric, and scored abstentions as incorrect. One Claude request repeatedly hit the output limit. A recovery rule added during collection scored it as empty and incorrect for both unrestricted and joint RepLLaMA at depth five. Excluding that question left the loss reduction unchanged.

\paragraph{Answer preservation.}
A question is eligible if the reader achieves exact match (EM) with BM25 at any tested depth. For each eligible question and candidate retriever, we record a single loss if the policy fails to preserve at least one such match at its original depth. Answer correctness can change in either direction as context grows. We resampled questions jointly across readers, policies, candidates, and depths 10,000 times for nominal 95\% percentile intervals without multiplicity adjustment.

Joint switching reduced answer loss relative to unrestricted replacement for every reader (Table~\ref{tab:reader}). The reduction was 8.59 pp [3.96, 13.83] for GPT-5.4 mini, 12.67 pp [6.58, 19.40] for GPT-6 Luna, and 7.41 pp [3.47, 11.90] for Claude Sonnet 4.6. For Claude, losses fell from 49 to 33 of 216 eligible pairs. Because eligibility depends on the reader, we repeated the comparison on the 69 questions eligible for all three. The respective reductions were 10.87, 13.04, and 8.70 pp. 

Preserving these answers came at a cost. Overall EM fell by 2.06, 1.44, and 2.11 pp relative to unrestricted replacement, retaining 83.91\%, 85.95\%, and 81.99\% of its gain over BM25.

\paragraph{Alternative policies.}
Against frequency-matched random switching, loss reductions were 2.34 pp [$-1.34$, 6.39], 6.08 pp [1.11, 11.32], and 1.93 pp [$-1.34$, 5.53]. Only GPT-6 Luna's interval excluded zero. All EM difference intervals against random switching included zero. Claude's observed loss was lower with fusion, though the RRF-minus-joint difference was uncertain at $-1.39$ pp [$-8.42$, 5.31].

\section{Limitations and Conclusion}
\paragraph{Limitations.}
Incomplete judgments may penalize useful pages, selected excerpts may omit answers, and EM misses paraphrases. All readers share one NQ sample. We reused valid responses to identical inputs across policies, so the study does not estimate variation across repeated generations. Intervals omit variation across prompts, fits, and model updates. Distribution shifts can break exchangeability. A service that requires a high-probability upper bound for its deployed policy would need a stronger criterion than marginal risk control. Our offline evaluation excludes the latency and cost of computing both rankings.

\paragraph{Conclusion.}
The earliest evaluated depth at which BM25 succeeds identifies what an upgrade must preserve for each query. Checking only the longest list missed nearly four in five regressions. Joint calibration reduced these losses while narrowly missing the empirical target. The clearest downstream benefit was relative to unrestricted replacement, with readers retaining most of the gain in answer accuracy.
\\

\noindent\textbf{Code:}\\
\url{https://github.com/aimalrehman92/calibrated-retriever-upgrades}

\section*{Generative AI disclosure}
OpenAI ChatGPT (including Codex) assisted in developing the study design, code, and polishing this manuscript. GPT-5.4 mini, GPT-6 Luna and Claude Sonnet 4.6 generated the experimental answers described in Section~5. No model judged answer correctness.

\end{document}